\documentclass{optica-article}

\journal{opticajournal} 

\articletype{Research Article}

\usepackage{lineno}
\usepackage{tabularx}
\begin{document}

\title{Optimising isotropic and polarisation Fourier ptychography microscopy through open-source simulation and physics-informed deep learning}

\author{Fraser Eadie,\authormark{1, 2} Lewis D. Walker, \authormark{3, 4} Dylan Fowler, \authormark{1} Matthew P. Gibbins, \authormark{2} Carsten Schulte, \authormark{1} Gail McConnell, \authormark{3} Giuseppe Di Caprio, \authormark{5, 6} and Akhil Kallepalli\authormark{1, 7 *} }

\address{\authormark{1} Department of Biomedical Engineering, University of Strathclyde, Glasgow, United Kingdom\\}
\address{\authormark{2} School of Infection and Immunity, University of Glasgow, Glasgow, United Kingdom\\}
\address{\authormark{3} Strathclyde Institute of Pharmacy and Biomedical Sciences, University of Strathclyde, Glasgow, United Kingdom\\}
\address{\authormark{4} Department of Chemical and Biological Sciences, National Physical Laboratory, Teddington, United Kingdom\\}
\address{\authormark{5} Centre for the Cellular Microenvironment, Department of Biomedical Engineering,
University of Strathclyde, Glasgow, United Kingdom}
\address{\authormark{6} School of Molecular Biosciences, University of Glasgow, Glasgow, United Kingdom\\}
\address{\authormark{7} School of Physics and Astronomy, University of Glasgow, Glasgow, United Kingdom\\}

\email{\authormark{*}akhil.kallepalli@strath.ac.uk} 


\begin{abstract*}
Fourier ptychography microscopy (FPM) enables high-resolution imaging across large fields of view by adapting a conventional microscope's illumination hardware to provide multi-angle illumination. Using PyTorch, we simulate both conventional FPM and polarisation-sensitive FPM (PS-FPM) to image isotropic and anisotropic biological specimens. We enhance the investigation of specimens exhibiting anisotropic properties, such as birefringence, retardance and slow-axis orientation. We additionally improve PS-FPM using open-source simulations and reconstruction algorithms. Subsequently, we present and experimentally validate open-source (Python) software for both FPM (isotropic) and PS-FPM. We combine embedded pupil function recovery with data-driven calibration of illumination geometry and lens aberrations, vectorial reconstruction of the two orthogonal field components, and an untrained, physics-informed convolutional network that refines the low-frequency phase against measured data. We successfully measure the retardance and slow axis orientation of gelatin fibres and detect hemozoin in \textit{P. falciparum}-infected red blood cells by measuring the effective linear anisotropy. 

\end{abstract*}

\section{Introduction}
\label{sec:intro}
Fourier ptychography microscopy (FPM) modifies standard microscopy by replacing the normal illumination with a light-emitting diode (LED) array, enabling large field-of-view (FOV), high-resolution imaging by synthetically extending the aperture limit \cite{zheng2013wide}. To achieve this, the system combines multiple images of the sample taken at different illumination angles to increase the final spatial resolution of the image. Typically, the technique estimates the phase of each image and reconstructs them into a single high-resolution, large-FOV image. FPM has been used in a wide range of applications, such as X-ray \cite{Wakonig2019}, ultraviolet \cite{park2023}, colour \cite{ZHANG2024108385}, and polarisation-sensitive imaging \cite{Mayani2022-qk}. Light polarisation plays a significant role in the optical properties of the object and, when utilised, provides additional contrast in the resulting images \cite{Collett2005-mr}. Polarisation-sensitive Fourier ptychography microscopy (PS-FPM) is a relatively novel subfield of Fourier ptychography that captures high-resolution images of an object with enhanced contrast and phase information \cite{Song, GholamiMayani:22}.  By manipulating the polarisation of the imaging light, PS-FPM can extract information about surface texture, material properties, and the orientation of the structure of the object that conventional imaging would otherwise miss \cite{Fouch2025}. There are several modern PS-FPM systems. Song et al. combined circular-polarised LED illumination with a pixelated polarisation camera to recover retardance and optic-axis information \cite{Song}. Dai et al. modified the FPM setup to use the full $2\times2$ Jones matrix using two polarisers and a Gauss-Newton solver, which corrected polarisation-dependent aberrations \cite{Dai2022-bh}. Mayani et al. used a high numerical aperture (NA) dome for illumination to reach a half-pitch resolution of 244 nm, reconstructing each analyser channel separately and correcting the sign convention of the estimator \cite{GholamiMayani:22}. More recent work has removed the polarisation camera by splitting the pupil with orthogonal polarisers \cite{chae2025}, moved to lensless imaging with a mask-modulated polarisation sensor \cite{Kim2023}, and applied rotating-analyser PS-FPM to petrographic thin sections \cite{Fouch2025}.

However, there are limitations in hardware analysis, optimisation of reconstruction algorithms, and modelling of the wave propagation through the system. Creating simulation software will improve understanding of the system and provide ground truth for testing optimal acquisition methods without trial and error. For example, hidden ambiguities can be revealed before needing real data, and, importantly, algorithm errors in the reconstruction process can be identified. In this work, simulation showed that both an elliptical input state and specimen dichroism bias the single-state slow axis, and that for hemozoin, this bias cannot be removed without a second input polarisation state. Simulation also separates the effect of each reconstruction step from hardware errors, which is not possible with experimental data alone. A critical problem in previous work on PS-FPM was the assumption of an ideal circularly polarised input. The two published sign conventions of the single-state estimator differ by 90$^\circ$, and neither has been tested on a specimen with a known birefringence sign. In addition, the single-state estimator treats every anisotropic signal as birefringence, whereas many biological absorbers, such as the malaria pigment (hemozoin), are also dichroic. What a single-state measurement reports for such specimens, particularly when they are smaller than the resolution limit, has not been tested. 

We present Python software to simulate isotropic and PS-FPM systems separately, using several open-source algorithms to model wave propagation through each system. The code is open access (openly available from the University of Strathclyde KnowledgeBase) \cite{data}, to increase accessibility for the Fourier ptychography field. For a sample, we simulate detection and optical property measurements of hemozoin in malaria-infected red blood cells (RBCs), using crystal sizes and optical constants from the literature, including both birefringence and dichroism. We show via simulation that two input states separate hemozoin retardance and dichroism and recover its orientation to within $\sim$3$^\circ$ in early trophozoites, whereas in late-stage parasites orientation is limited to $\sim$20$^\circ$ by disorder among the crystals in the digestive vacuole.

In the early stages of FPM, phase-retrieval algorithms have been used, and more recent advances leverage deep learning to improve reconstructed image quality \cite{LeCun2015, Nguyen:18, DL_Lucas, ZHANG2023109088, Wu2023-vx}. We combine embedded pupil function recovery (EPRY) with data-driven calibration of the illumination geometry and lens aberrations, and a vectorial reconstruction of the two orthogonal field components. Additionally, we employ a convolutional neural network (CNN) to enhance low-frequency image reconstruction, using classic EPRY as a base to ensure it only improves quality. On a 1951 USAF target, the reconstruction resolves 274 nm, the theoretical limit of the synthetic aperture.

We measure the illumination state on cell-free glass in every dataset, use the USAF target to measure the noise floor and edge artefacts, use polarised film to fix the angular reference frame, and use potato starch to test the fast/slow-axis assignment (Section~\ref{sec:exp}). The starch test shows that, for our illumination handedness, the single-state estimator returns the fast axis in all 47 granules measured.

In experiments, we use a calibrated PS-FPM system to image gelatin fibres to measure their optical alignment (a common technique in cell analysis) and malaria-infected RBCs to detect birefringent hemozoin crystals. The fibres are birefringent but not dichroic, and their measured slow axis follows the direction of each individual fibre. Hemozoin is both birefringent and dichroic and smaller than the resolution limit, so a single input state detects it but cannot separate the two effects; the simulation shows that a second input state can. We image the field with a singular input state (circular polariser only). We detected 48 hemozoin candidates with $ \geq 6\sigma$ and 0 expected false positives. 

\section{Theory}
\label{sec:theory}

\subsection{Isotropic FPM}
\label{sec:scalar}
The scalar reconstruction is based on EPRY \cite{Ou2014-aj}, which simultaneously recovers the object spectrum and the pupil. As scalar input, we use the total intensity ($S_0$) of each of the polarisation angle intensity inputs ($I_0, I_{45}, I_{90}, I_{135} $), on the camera $S_0 = \tfrac12(I_{0}+I_{45}+I_{90}+I_{135})$, which is independent of the illumination polarisation. We initialise the object spectrum from the centre-LED image. For each LED, we multiply the corresponding spectral sub-region by the pupil and inverse-transform it to predict the low-resolution field $\psi$. The low-resolution field parameter modulus is then replaced by the measured amplitude,
\begin{equation}
  \psi_{\mathrm{new}} = \sqrt{I_{\mathrm{meas}}}\;\frac{\psi}{|\psi|},
\end{equation}
and we propagate the difference back into the object spectrum and, after five passes, into the pupil. The EPRY algorithm uses alternating projection via four critical steps to retrieve the phase information \cite{Ou2014-aj}: Predict - Uses the current 'best' estimate of the high-resolution object spectrum and extracts the circular sub-region $O_{sub}$ corresponding to the wavevector positions ($k_x, k_y$) of the LED. Then multiply by the pupil ($P(u,v)$, modelled as a coherent transfer function) and inverse Fourier transform to predict the low-resolution complex field that should reach the camera shown by Eq. (2):
    \begin{equation}
        \varphi_{pred}(x,y) = \mathscr{F} ^{-1}\{O_{sub}(u, v) \cdot P(u,v)\}
    \end{equation}
Apply the modulus constraint using the measured true amplitude (i.e., the square root of the recorded intensity) to keep the predicted phase while replacing the predicted amplitude with the measured amplitude. Next, we Fourier transform the field back to spectrum space and update the object sub-region so the next iteration predicts a value closer to the measurement. The critical part is EPRY, where lens aberrations cause the recovered pupil to deviate from a perfect disc. EPRY refines the pupil phase to improve pupil shape and, therefore, the point-spread function.

We repeat these four steps many times for all LEDs to converge the algorithm on a single complex object and pupil, improving each measurement. We regularise the pupil step as in rPIE \cite{Maiden:17} and confine it to the objective NA. Three practical additions matter for experimental data: (i) The illumination wavevector of each LED is treated with sub-pixel accuracy, by cropping the spectrum at the nearest Fourier pixel and shifting the pupil support by the fractional remainder; (ii) a brightness gain is estimated for each LED relative to the centre LED, absorbing LED-to-LED intensity variation; and (iii) the iteration with the lowest data residual is returned, because the residual of experimental data typically reaches a minimum after about five passes and then rises slowly as pupil and object drift. We process the field in overlapping tiles of {132~\textmu m} with cosine-blending windows, segmenting the image into 16 tiles (more tiles add a grainy effect without additional resolution). To correct for sample tilt and field curvature, we estimate defocus across the field and fit a smooth focus surface (see \cite{data}); thicker or strongly scattering specimens instead require a multislice model."

\subsection{Vectorial forward model}
\label{sec:vecmodel}
Isotropic FPM assumes the sample specimen is a scalar transmission function when recovering a single complex field.
However, this scalar treatment only recovers a single complex transmission per pixel and cannot represent a birefringent specimen, whose effect on the illuminating field is described by a spatially varying $2\times2$ Jones matrix $\mathbf{J}(x,y)$. We have thus extended the reconstruction to the vectorial regime, as in Song and Dai et al. \cite{Song, Dai2022-bh}. We do this to recover two orthogonal output field components, $E_x(x,y)$ and $E_y(x,y)$, related to the incident field by $\mathbf{E}_\mathrm{out} = \mathbf{J}\, \mathbf{E}_{\mathrm{in}}$. For illumination, the two field components propagate through the shared pupil, and the pixelated wire-grid polariser array of the camera projects the combined field onto the transmission axis of the analyser, yielding the predicted intensity in each of the four analyser channels. We use $O_x$ and $O_y$ for the spectra of the two orthogonal components of $\mathbf{J}\mathbf{E}_\mathrm{in}$, which pass through the same objective pupil $P(\mathbf{u})$. The low-resolution field reaching the camera for LED $i$ is therefore given by:
\begin{equation}
  \boldsymbol{\psi}_i(x,y) =
  \begin{pmatrix} \psi_{x,i} \\ \psi_{y,i} \end{pmatrix} =
  \mathcal{F}^{-1}\left\{
  \begin{pmatrix} O_x(\mathbf{u}-\mathbf{u}_i) \\ O_y(\mathbf{u}-\mathbf{u}_i) \end{pmatrix}
  P(\mathbf{u}) \right\},
  \qquad \mathbf{u}_i = \mathbf{k}_i/2\pi
\end{equation}

The pixelated wire-grid array projects this field onto the four analyser axes $\mathbf{a}_c = (\cos c, \sin c)^\mathrm{T}$, $c \in \{0^\circ, 45^\circ, 90^\circ, 135^\circ\}$, giving the four measured channel intensities
\begin{equation}
  I_{c,i}(x,y) = \left| \mathbf{a}_c \cdot \boldsymbol{\psi}_i(x,y) \right|^2
\end{equation}

\subsection{Camera and analyser model}
\label{sec:camera}
The camera has four analyser channels that are separated and kept as individual images, so each channel is sampled at twice the native pixel pitch (345~nm in the image plane). We resample each channel to the centre of its $2\times2$ block using a quarter superpixel, so all four describe the same object point; without this, sharp edges alone produce a spurious polarisation signal.

\subsection{Vectorial reconstruction}
\label{sec:vecrecon}
We recover the fields $O_x$ and $O_y$, together with a single shared pupil $P$, on an 86~nm grid, corresponding to four times the channel sampling rate. We initialise the pupil using the calibrated aberrations and measured defocus (Section~2.5).
Following the scalar method described above, we process the LEDs in order of increasing illumination NA, representing each wavevector of the LED to subpixel accuracy. For each LED, the amplitudes of the predicted channel fields $\mathbf{a}_c\cdot\boldsymbol{\psi}_i$ are replaced by the measured amplitudes $\sqrt{g_i I_{c,i}}$, while their phases are retained, where $g_i$ denotes the per-LED brightness gain. The resulting corrections from the four channels are then combined into a single joint correction for both field components:

\begin{equation}
  \Delta\boldsymbol{\psi}_i = \frac{1}{2} \sum_{c} \mathbf{a}_c
  \left( \sqrt{g_i I_{c,i}}\,
  \frac{\mathbf{a}_c\cdot\boldsymbol{\psi}_i}{|\mathbf{a}_c\cdot\boldsymbol{\psi}_i|}
  - \mathbf{a}_c\cdot\boldsymbol{\psi}_i \right)
\end{equation}
where the summation $\sum_c \mathbf{a}_c \mathbf{a}_c^\mathrm{T} = 2\,\mathbf{I}$; gives the total intensity for the four analysers. The factor $\tfrac{1}{2}$ yields the exact least-squares inverse of the analyser projection. The $E_x$ and $E_y$ components are therefore updated jointly rather than channel by channel. We transform the correction back into the spectral domain and add it to the corresponding sub-regions of $O_x$ and $O_y$ using the conventional $P^{*}/\max|P|^{2}$ weighting \cite{MAIDEN20091256}. After the first 5 passes, we also update the shared pupil using an rPIE-regularised step \cite{Maiden:17}, with a regularisation parameter of 0.05 and weighting by $|O_x|^2 + |O_y|^2$. We perform more iterations (40) than our isotropic FPM code, because vectorial reconstruction is more complex than scalar reconstruction, which uses only 16 iterations. Varying the pupil regularisation, number of passes and pupil start changed the data residual by 9.7\%; additional passes sharpened fine detail but increased grain. We retain the iteration with the lowest residual. The reconstruction uses the same tiling scheme, per-tile defocus correction, and cosine blending as the scalar reconstruction. Within each tile, we constrain the low-frequency total intensity $S_0$ to match the centre-LED image using a single real-valued scaling factor common to both orthogonal components, preserving the polarisation state. For vectorial reconstruction we need to recover an unknown constant phase common to both components, while their relative phase and hence the birefringence are fixed by the interference terms recorded in the $45^\circ$ and $135^\circ$ analyser channels. For each tile, we remove the phase tilt from the component aligned with the input state illumination polarisation before aligning the constant phase of the tile with its blended surroundings. Both operations apply the same phase factor to both field components, thereby preserving their relative phase.

\subsection{Calibration and pre-processing}
\label{sec:selfcal}
FPM is very sensitive to errors in the assumed illumination angles. An error of a few Fourier pixels misplaces each LED spectrum, causing ghosting and blur in the object and a regular lattice of spots in the recovered pupil. We therefore calibrate the system in four steps, all on the central tile: First, we subtract a dark-frame pattern, scaled for each LED's exposure and gain, and reject saturated dark sets, replacing only pixels that are hot or flicker relative to their neighbours (fewer than 0.2\% of pixels). Because the camera gain did not deliver its nominal factor (0.45–0.9$\times$ measured), we measure the relative exposure of each setting from LEDs on the same illumination ring and normalise every frame by the measured factor. Second, we measure the pupil radius and brightfield illumination angles from the circles in each brightfield spectrum \cite{Eckert:18}, and fit a physical array model (height, lateral offset, rotation, and axis mapping) to them. We calibrated the geometry on the USAF target and then stored it. Third, we refine the starting pupil, comprising defocus, astigmatism, coma, and spherical aberration as Zernike terms, and the array model using a pattern search that minimises the data residual of the full reconstruction. We extend the model to include LED board tilt and effective NA, following Zheng \cite{Zheng2022tilt} and Sun \cite{Sun2016}. Each accepted step lowers the residual, and because we fit only a handful of physical parameters, the refinement cannot drift as free per-LED corrections can. Fourth, we exclude LEDs whose misfit exceeds 2.5 times that of LEDs at the same illumination angle (faulty, saturated, or grossly misplaced) from all reconstructions. We then reuse the stored geometry, aberrations, and excluded LEDs for sparse biological samples that scatter too weakly to calibrate themselves.

\subsection{Physics-informed reconstruction}
\label{sec:cnn}
EPRY constrains the low spatial-frequency phase only weakly, especially for sparse, weakly scattering samples. Without retraining on example data, we therefore take the converged complex field $O=|O|e^{i\phi}$ from the tiled scalar reconstruction as a fixed starting point and, for each tile, optimise a phase-only correction $\Delta\phi$, so that the refined field is $O\,e^{i\Delta\phi}$ and the amplitude is preserved exactly. $\Delta\phi$ is not optimised pixel by pixel; it is the output of a compact, untrained four-layer convolutional network $f_{\mathbf w}$ with weights $\mathbf w$, acting as a deep image prior \cite{ulyanovdip}. The network input is fixed, consisting of the normalised amplitude and the cosine and sine of the EPRY phase, and its output is band-limited by a Fourier-domain low-pass filter $H$ with a cutoff fraction of 0.15 NA radius:
\begin{equation}
  \Delta\phi_{\mathbf w} = \mathcal{F}^{-1}\Big\{ H \cdot \mathcal{F}\big\{
  f_{\mathbf w}\big(|O|/\max|O|,\ \cos\phi,\ \sin\phi\big) \big\} \Big\}.
  \label{eq:dip_output}
\end{equation}
The final layer of $f_{\mathbf w}$ is initialised to zero, so that $\Delta\phi=0$ at the start and optimisation begins from the EPRY result. The correction is therefore confined to the low-frequency phase and cannot add resolution, which comes from the EPRY reconstruction.

The weights are found in a self-supervised manner: the refined field is passed through the same forward model as the reconstruction (the recovered pupil $P$ for each tile, sub-pixel illumination wavevectors $\mathbf k_j$ and a fitted per-LED brightness scale $s_j$) and must reproduce the
measured low-resolution intensities $I_j$,
\begin{equation}
  \mathbf w^{*} = \arg\min_{\mathbf w} \sum_{j\in\mathcal S}
  \Big\| \sqrt{I_j} - \sqrt{s_j}\,\Big|\mathcal{F}^{-1}\big\{ P(\mathbf k)\,
  \tilde O_{\mathbf w}(\mathbf k-\mathbf k_j) \big\}\Big| \Big\|_2^2
  + \lambda_2 \|\Delta\phi_{\mathbf w}\|_2^2 + \lambda_{\mathrm{TV}}\,\mathrm{TV}(\Delta\phi_{\mathbf w}),
  \label{eq:dip_loss}
\end{equation}
where $\tilde O_{\mathbf w}=\mathcal F\{O\,e^{i\Delta\phi_{\mathbf w}}\}$ and $\mathcal S$ is a random subset of 24 LEDs plus the four most central LEDs (i.e. a cross pattern), redrawn at every step. The weights are updated with Adam \cite{ADAM} (100 steps, learning rate $3\times10^{-3}$), and the final correction is $\Delta\phi=\Delta\phi_{\mathbf w^{*}}$. For PS-FPM, the same refinement applies a single common correction $\Delta\phi$ to both $E_x$ and $E_y$. The data term in Eq.~(\ref{eq:dip_loss}) is then the full four-analyser forward model, and because a common phase factor cancels in the phase
difference between $E_x$ and $E_y$, the relative phase, and hence the birefringence, remains unchanged.

\subsection{Birefringence extraction: retardance and slow-axis orientation}
\label{sec:biref}
 Following the single-input-state, four-analyser formalism of Song et al.~\cite{Song} and Kim et al.~\cite{Kim2023}, a thin, non-depolarising linear retarder of retardance $\delta$ and slow axis $\theta$ gives the analyser intensities
\begin{align}
    I_{0}   &= \tfrac{I}{2}\bigl(1 - \sigma\sin\delta\sin 2\theta\bigr), &
    I_{90}  &= \tfrac{I}{2}\bigl(1 + \sigma\sin\delta\sin 2\theta\bigr), \\
    I_{45}  &= \tfrac{I}{2}\bigl(1 + \sigma\sin\delta\cos 2\theta\bigr), &
    I_{135} &= \tfrac{I}{2}\bigl(1 - \sigma\sin\delta\cos 2\theta\bigr),
\end{align}
for fields $\propto e^{i(kz-\omega t)}$. The self-normalising ratios
\begin{equation}
    Q_1 = \frac{I_{90}-I_{0}}{I_{90}+I_{0}} = \sigma\sin\delta\sin 2\theta, \qquad
    Q_2 = \frac{I_{45}-I_{135}}{I_{45}+I_{135}} = \sigma\sin\delta\cos 2\theta
    \label{eq:Q}
\end{equation} 

give
\begin{equation}
    \delta = \arcsin\sqrt{Q_1^2+Q_2^2}\in[0,\pi/2], \qquad
    \theta = \tfrac12\operatorname{atan2}\!\left(\sigma Q_1,\,\sigma Q_2\right)\in[0^\circ,180^\circ).
    \label{eq:retardance}
\end{equation}
Eq.~\eqref{eq:retardance} is exact for a pure retarder and uses only intensity ratios, so it is insensitive to the absolute normalisation. We apply Eq. (11) at camera resolution to the raw channels (a median over the 10 central brightfield LEDs, referenced to the glass). At FPM resolution, we apply it to the Stokes parameters of the reconstructed fields $E_x, E_y$. These also give $s_3=\sigma\cos\delta$, which extends the retardance to the full range $\delta=\operatorname{atan2}(\sqrt{s_1^2+s_2^2},\,\sigma s_3)\in[0,\pi]$. Eq. (11) assumes a pure retarder, whereas dichroic specimens are treated in Section 5.4, where a two-state Jones method of acquisition is simulated. 

\subsection{Cell edge correction and hemozoin detection}
\label{sec:hz}
At cell edges, the reconstructed polarisation maps can contain a spurious signal that is not caused by birefringence. Several effects contribute to this artefact, including a small focus difference between the two polarisation components and refraction at steep edges. In each case, the cross-polarised field contains a spatially filtered copy of the co-polarised field. To suppress this artefact, we express the reconstructed field in the illumination-polarisation basis as $(E_{\sigma}, E_{-\sigma})$. Within 60\,\textmu m tiles, we fit $E_{-\sigma}$ by least squares to $E_{\sigma}$, its first derivatives, its Laplacian and the two edge-orientation terms $(\partial_{xx}-\partial_{yy})E_{\sigma}$ and $\partial_{xy}E_{\sigma}$. We then subtract the fit, and all polarisation maps are rebuilt from the cleaned fields. Because each tile contains thousands of edge pixels, the fit is determined by the edges; a crystal's response is local and is not a filtered copy of $E_{\sigma}$, so it is not removed. The camera-resolution estimator applies the same regression, using intensity-derived edge features, to the Stokes parameters for each LED.

We define the complex anisotropy signal
\begin{equation}
  Z = \sigma(Q_2 + iQ_1) = \sin\delta\, e^{2i\theta},
  \label{eq:Z}
\end{equation}
with $Q_1$, $Q_2$ from Eq.~(10). For a linearly dichroic specimen such as hemozoin, $Z$ measures the combined linear anisotropy (retardance and diattenuation) rather than retardance alone, and we use it for detection. Hemozoin crystals are compact, absorbing, and anisotropic, with each crystal having a single optic axis, so the phase of $Z$ remains approximately constant across a crystal. Residual edge signals, by contrast, are elongated and change sign across the edge. A candidate is accepted only if it satisfies all of the following criteria: $|Z|$ is filtered using a disc of radius $\rho = 0.3$\,\textmu m, from which the response of a surrounding annulus spanning $1.5\rho$-$2.8\rho$ is subtracted to remove the local background. The filtered response must exceed $8\sigma_n$, where $\sigma_n$ is calibrated by applying the same filter to cell interiors. The signal must remain coherent across the candidate, $|\langle Z\rangle_\rho| / \langle |Z| \rangle_\rho \geq 0.5$. This criterion requires a consistent value of $\theta$ across the candidate and therefore rejects derivative-like edge residuals, which tend to cancel spatially. The Hessian roundness at scale $\rho/\sqrt{2}$ must be at least 0.45. Roundness is the ratio of the smaller to the larger principal curvature, with 1 corresponding to a disc and 0 to a line. We apply this criterion independently to both $|Z|^2$ and the absorption map, defined by the relative black top-hat transform of the amplitude. The matched-filter darkness must exceed $3\sigma_n$, and the area of the dark region must not exceed 20\,\textmu m$^2$, so that pigment aggregates are included. The candidate must lie at least 0.5\,\textmu m from any segmented cell boundary. We evaluate candidates both inside and outside segmented cells because free pigment, pigment aggregates, and pigment within leucocytes may occur outside red blood cells. The birefringence and absorption peaks of one crystal can be a pixel apart, so we take each property as its best value within $\rho$ of the candidate and merge peaks closer than 1\,\textmu m. 
For each accepted candidate, we report its position, its area, and $\delta$ and $\theta$ from Eq.~(11) at its centre. For hemozoin, these are the magnitude and axis of the effective linear anisotropy.
We estimate the false-discovery rate using controls measured identically to the candidates. We place 5000 random positions in the same search area, at least $4\rho$ from accepted crystals, and measure each one in the same way as a candidate. Multiplying the fraction that passes by the number of independent candidate footprints ($A/\pi\rho^2$) gives the expected number of false detections at each threshold. To measure how well shape, coherence, and absorption reject edges without the boundary exclusion, we apply the same tests to 5000 cell-edge positions with the keep-out disabled.

\section{Simulation framework}
\label{sec:sim}
\begin{figure}
    \centering
    \includegraphics[width=0.75\linewidth]{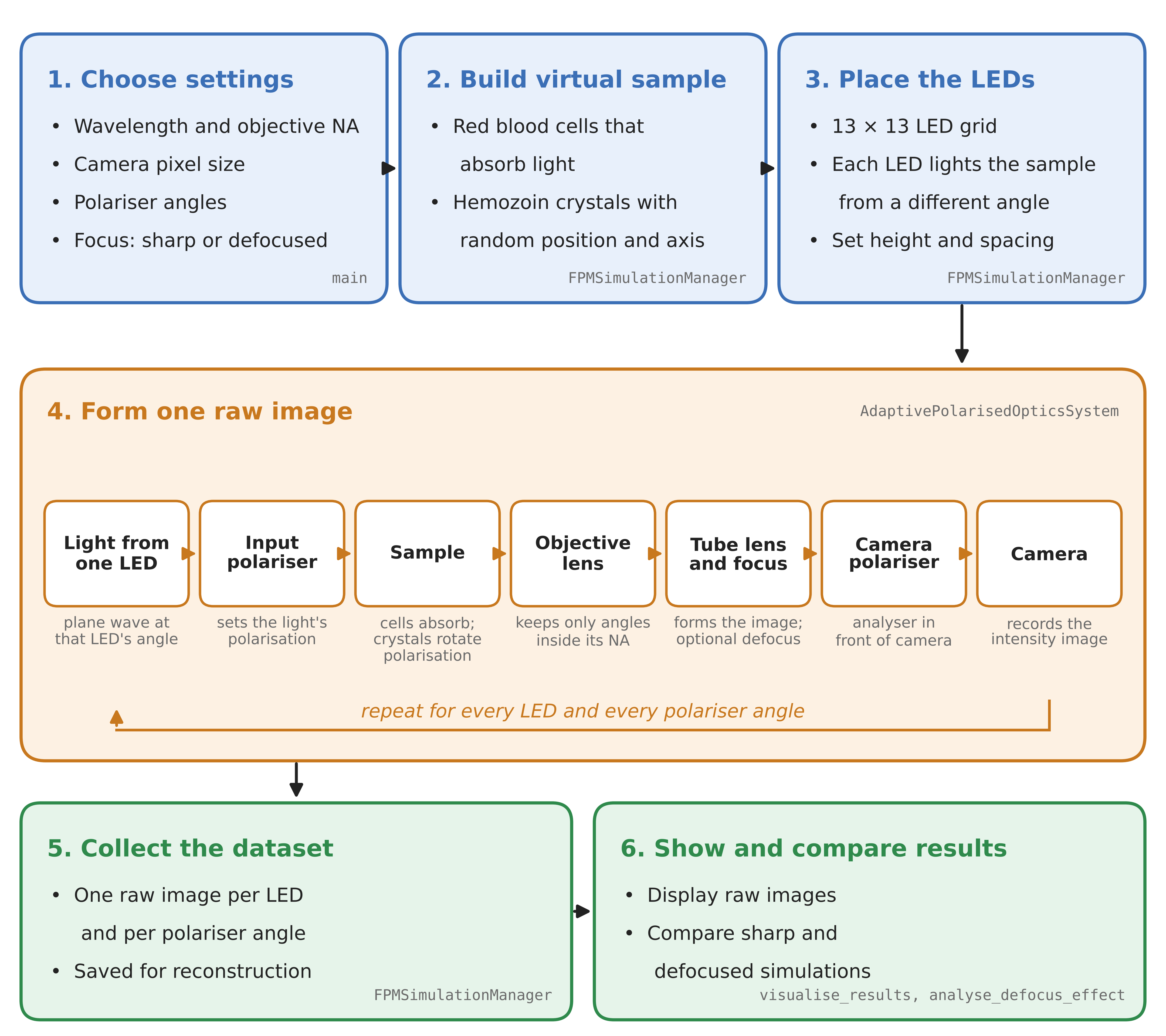}
    \caption{Diagram highlighting the key steps within the simulation where the sample is created, then the optical system is built before simulating the full light path from the LED array through both the sample and optical system.}
    \label{fig:flow}
\end{figure}

We used simulations to predict what FPM and PS-FPM can and cannot measure, using the ground truth outlined in the first contribution. We developed two simulations that project randomly and cross-polarised light through an optical microscope system to emulate isotropic and PS-FPM systems. The first part of the simulation uses PyTorch, following TorchOptics conventions \cite{filipovich2024torchopticsopensourcepythonlibrary}, to build the optical setup using classes and defined functions. We expanded the predefined coding classes to accurately simulate the propagation through the setup and its effects on hemozoin crystals within malaria-infected RBCs. The code begins by establishing the boundary conditions of the experiment in the simulation, before emulating the emission of the partially coherent wave from each LED, covering the Fourier space before the optical interaction with the sample, and finally generating the raw images (a flow diagram is shown in Fig. \ref{fig:flow}).

\subsection{PyTorch and TorchOptics}
PyTorch is an open-source library that provides ease-of-use access to deep learning frameworks and GPU-accelerated models \cite{PyTorch}. More recently, Filipovich et al. developed TorchOptics to target and optimise Fourier optics components and simulations within the PyTorch framework \cite{filipovich2024torchopticsopensourcepythonlibrary}. The library is extensive, covering a wide range of optical components and wave propagation across various systems. For this simulation, we follow the TorchOptics coding style and tailor it for both isotropic and polarisation-sensitive FPM. We create a system that simulates wave propagation emitted from each LED in the array, the effects of the circular polariser, the 4f optical system, and the polarisation-sensitive camera. At each stage, we represent wave propagation with a tensor matrix containing key physical properties; i.e., we use Jones matrices to model the effect of the emitted light passing through the circular polariser, and the coherent transfer function (CTF) to model the objective aperture. A critical aspect is that the simulation accounts for several physical effects that limit the quality of real FPM reconstruction: a bandlimited pupil, defocus, partial spatial coherence, and system noise. By incorporating these effects, users can toggle and `break' the system to see the effects of misalignment or phase miscalculations, among other common FPM problems.

\subsection{Simulated samples}
To showcase an isotropic FPM system, we generate a red blood sample with several optical properties \cite{Roggan1999, Bosschaart2013} and recover the raw on-axis central LED simulated reconstructed images shown in  Fig.~\ref{fig:sim_fpm}. To further highlight the simulated effects, we incorporate generated blood samples with birefringent hemozoin crystals sensitive to wave propagation within PS-FPM, using several known optical properties reported in published studies \cite{ROMAGOSA2004277, Kim:12, Inyushin2016}. The code generates a theoretical birefringent image of anisotropic hemozoin crystals, including randomisation of crystal positions and orientations. The simulation models the effects of varying the LED angle, hemozoin crystal angle, and polarised camera, detailing the intensity levels and phases observed by the camera. The crystals are idealised retarders, used to test the pipeline. After testing, we add a physically based hemozoin model, including dichroism; \textit{P. falciparum} sizes are approximately $100 \times 100 \times 500$ nm, with sub-resolution rendering, highlighting the maximum resolution capabilities of the system, shown in Figure 8. 

Both simulations show the brightfield and darkfield LEDs Fig.~\ref{fig:sim_fpm} before generating 169 low-resolution images (emulating a 13x13 LED array) and storing them in a folder. By building on TorchOptics, we simulated wave emission and propagation in a PS-FPM setup to generate a theoretical image of hemozoin crystals, revealing phase orientation and birefringence intensity. Open-source software provides an invaluable toolbox for Fourier optics simulations and supports practical optimisation methods, including parallel processing and gradient-based descent. In the next sections, we confirm the simulations with analogous experimental parameters and compare the reconstruction outputs to verify this approach. 

\section{Experimental Methods}
\label{sec:exp}

\subsection{Hardware}
\label{sec:hardware}
Illumination was provided by a programmable LED array (Adafruit $32\times32$) with a 6~mm pitch between each LED. Sequential illumination from the 169 LEDs ($13\times13$ diameter) at a wavelength of 520\,nm was controlled using an Adafruit RGB Matrix HAT on a Raspberry Pi configuration. In experiments, LEDs farther than $13\times13$ could not record usable darkfield signal. With a maximum illumination of 0.625\,NA, the light was captured by a 20x microscope objective with a numerical aperture of 0.40 (measured effective NA of 0.32). Images were captured using a Thorlabs Kiralux Polarization-Sensitive Camera (with sensor: Sony IMX264MZR, 3.45~\textmu m pixels; four wire-grid analyser orientations at $0^\circ$, $45^\circ$, $90^\circ$ and $135^\circ$ in $2\times2$ superpixels).

\begin{figure}[h!]
    \centering
    \includegraphics[width=0.6\linewidth]{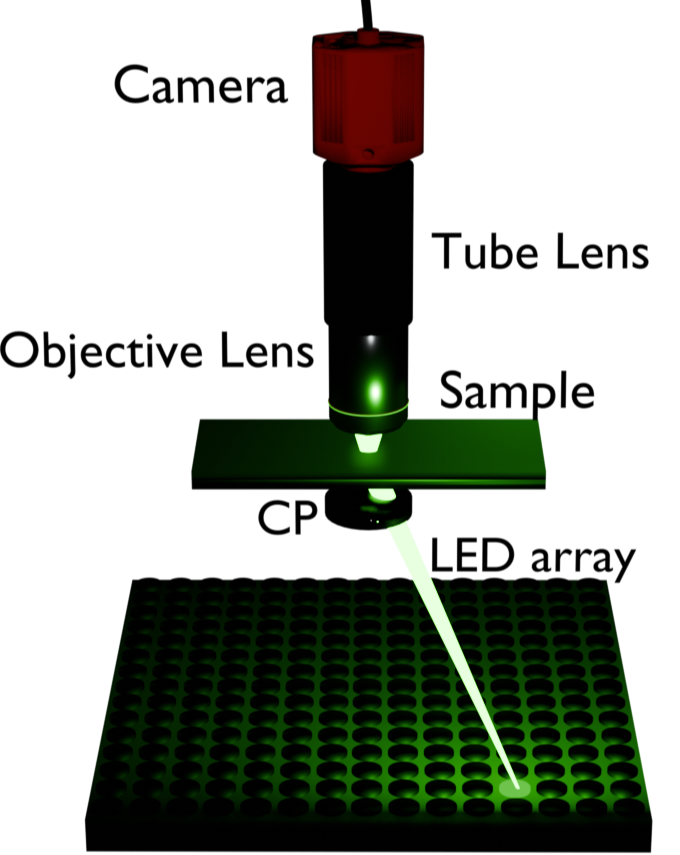}
    \caption{Diagram of the experimental setup for PS-FPM. Each LED sequentially illuminates the sample with circularly polarised (CP) light positioned on the optical axis between the LED array and the sample plane. An infinite conjugate image system, consisting of a 20\,x, 0.4\,NA objective lens and a Tube Lens, f = 180\,mm, was constructed using optomechanical hardware to collect the light and focus the specimen onto the 2x2 camera array.  }
    \label{fig:Setup}
\end{figure}

A circularly polarised filter (Thorlabs CP1L633) was positioned in the optical axis and the sample plane to convert unpolarised light from each LED illumination before reaching the sample (see Fig. \ref{fig:Setup}). We do not assume its output state; we measure it from the cell-free glass in every dataset \ref{sec:calproc}.

\subsection{Samples and preparation}
\label{sec:samples}
To prepare the malarial blood smears, a small drop of infected human blood was placed on a clean slide and spread with the edge of a second slide. This created a thin monolayer of cells. The slide was then dried completely, before 30 seconds of incubation in methanol 8 dips in Hemacolor Solution 2 - red (SLS). Once again briefly washed off under tap water, then 1-minute incubation in Hemacolor Solution 3 - blue (SLS). Again briefly washed off under tap water before air drying. Parasitaemia is calculated as a percentage of infected RBCs, counted with a Zeiss (100x, 1.25 NA oil-immersion objective) microscope.

To prepare the gelatin fibres, glass coverslips (24 x 24 mm) were cleaned by sonication in 10\% (v/v) Decon90 detergent for 5 min, rinsed in deionised water, and sonicated further in 95\% ethanol for 5 min. Coverslips were then plasma-treated (Zepto plasma asher, Diener Electronic, oxygen, 6 psi) at 100\,W for 21\,s to deposit surface hydroxyl groups and clear debris. Gelatin powder (Porcine, type A, Sigma-Aldrich) was dissolved in 1,1,1,3,3,3-Hexafluoro-2-propanol solvent at 2.5\% (w/v) to create a polymer solution. Electrospun fibres were deposited at 14 kV through a (16-gauge) blunt-ended needle with a 10 cm tip-to-collector distance, at a syringe pump flow rate of $4\,\mu l/min$ for 40 min. Fibres were collected on a rotating disc at 2,500 rpm, at room temperature and ~37\% relative humidity. Fibres were then crosslinked to glass coverslips in 99\% glutaraldehyde vapour in a sealed box for 30 min. 

For the starch crystals, potato was sliced thinly with a scalpel. The surface was scraped with the edge of the scalpel to collect the juice (which contains starch granules). The scraped material was then collected and mixed with distilled water (5\,ml mixed with $50\,\mu l$ of water). A drop of the suspended starch was then placed on a clean glass slide, immersion oil was added, and a glass coverslip was placed over it whilst carefully avoiding air bubbles.

\subsection{Calibration procedures}
\label{sec:calproc}
All calibration was acquired with the same illumination, camera settings and processing as the specimen datasets, using single centre-LED frames (raw polarisation mosaic, 10 frames averaged) unless stated otherwise. The input polarisation was measured on cell-free glass in every dataset from the four analyser channels, giving the degree of linear polarisation (DoLP) and azimuth. The variation across the field of view and for different brightfield LEDs was assessed in $\sim$50~\textmu m blocks. To measure the noise floor and edge artefacts, a high-resolution USAF 1951 target (2015a Ready Optics, Calabasas, CA, USA) was imaged under the nine central LEDs. The apparent retardance was measured on clear glass away from the bars to measure the noise floor. Additionally, the apparent retardance was measured within one superpixel of the chrome edges (edge artefact), with and without sub-pixel alignment of the analyser channels. The apparent axis at the edges was then compared with the local edge direction. A linear polarising film was used as a reference, with its transmission axis (found by extinction of Brewster-angle reflections) marked by a hair laid along it. The camera was rotated through 14 orientations spanning $180^\circ$, with three frames at each. In each frame, the hair direction was measured from the intensity image and the polarisation azimuth from the clear film. A linear fit of azimuth against hair direction gives the sign (mirrored or not) and the offset of the analyser frame relative to the image. In the starch solution, we imaged five regions of interest (ROI) of the sample. For each granule, the hilum was located by fitting a radial model to the measured slow-axis map, and the measured axis was compared with the radial direction in the granule interior, excluding a 1.5~\textmu m rim. In the gelatin-fibre dataset, the fibre direction was measured independently from the amplitude image, and compared pixel by pixel and per fibre segment with the measured slow axis. Because the fibres cover all orientations, this tests whether the measured axis follows the sample or is fixed to the instrument.

\section{Results}
\label{sec:results}

The results are ordered by contribution. For each, the simulation prediction is given first, followed by the experiment.

\subsection{Reconstruction and resolution}
\label{sec:res_recon}

\begin{figure}[htbp]
    \centering
    \includegraphics[width=\textwidth]{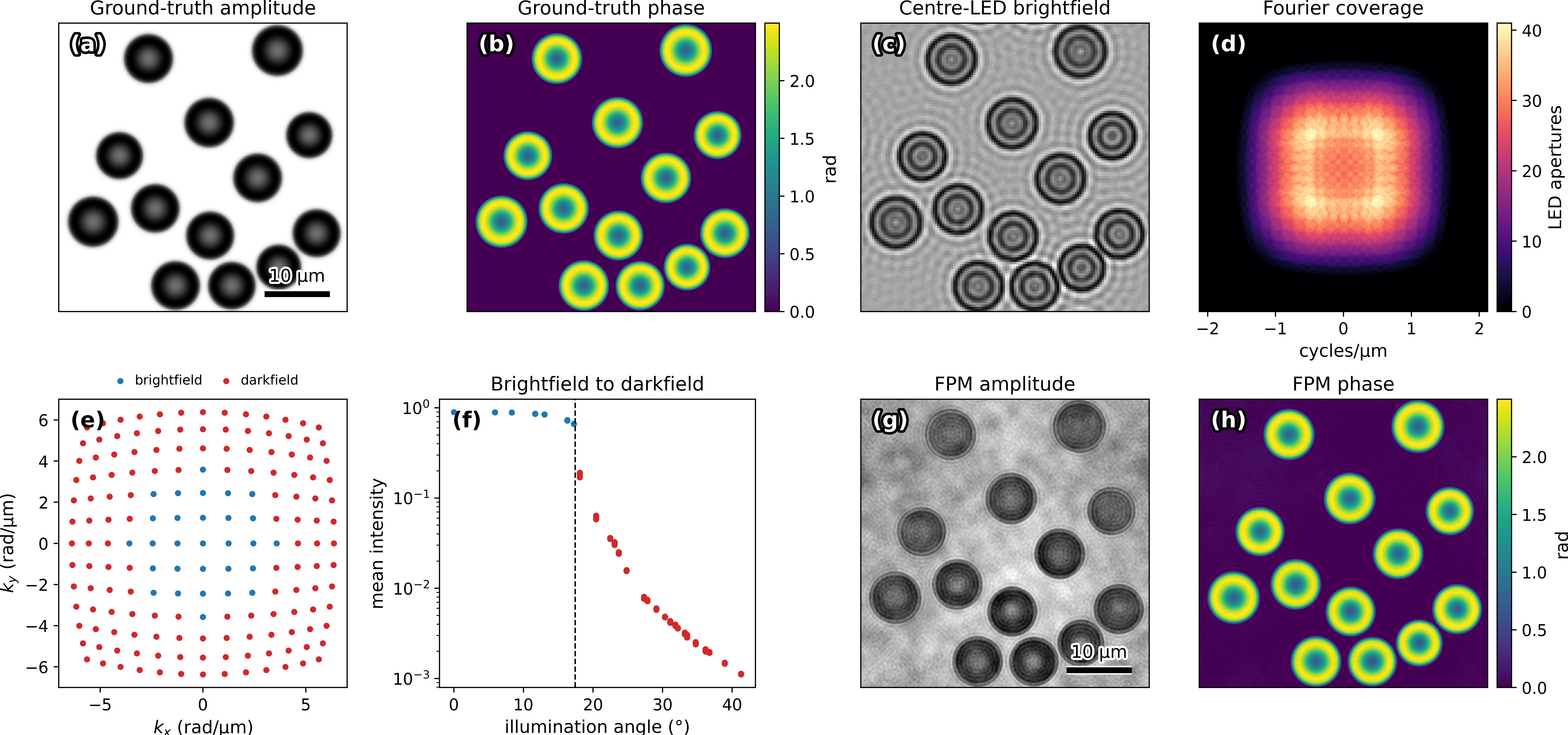}
    \caption{The end-to-end pipeline of the simulation replicating isotropic FPM. (a) and (b) the ground truth amplitude and phase, respectively, while (c) depicts the brightfield image generated with the centre LED. The simulated Fourier space coverage is illustrated in (d). The LED layout in k-space, demonstrating brightfield and darkfield LEDs, is depicted in (e), and (f) depicts the transition from brightfield to darkfield LEDs. (g) and (h) are the simulated reconstructed FPM amplitude and phase images, respectively.}
    \label{fig:sim_fpm}
\end{figure}

We first tested whether the calibrated reconstruction reaches the resolution limit of the synthetic aperture, in simulation and on a USAF target. Figure~\ref{fig:sim_fpm} shows the isotropic FPM simulation: the ground truth, the centre-LED brightfield image, the Fourier coverage, the brightfield-to-darkfield transition and the reconstructed amplitude and phase. The reconstructed amplitude and phase correlated with the ground truth at 0.935 $\pm$ 0.01 and 0.9994 $\pm$ 0.0002, respectively, and the phase RMSE was 0.034 $\pm$ 0.005\,rad over n=25 random samples.

\begin{figure}[htbp]
    \centering
    \includegraphics[width=\textwidth]{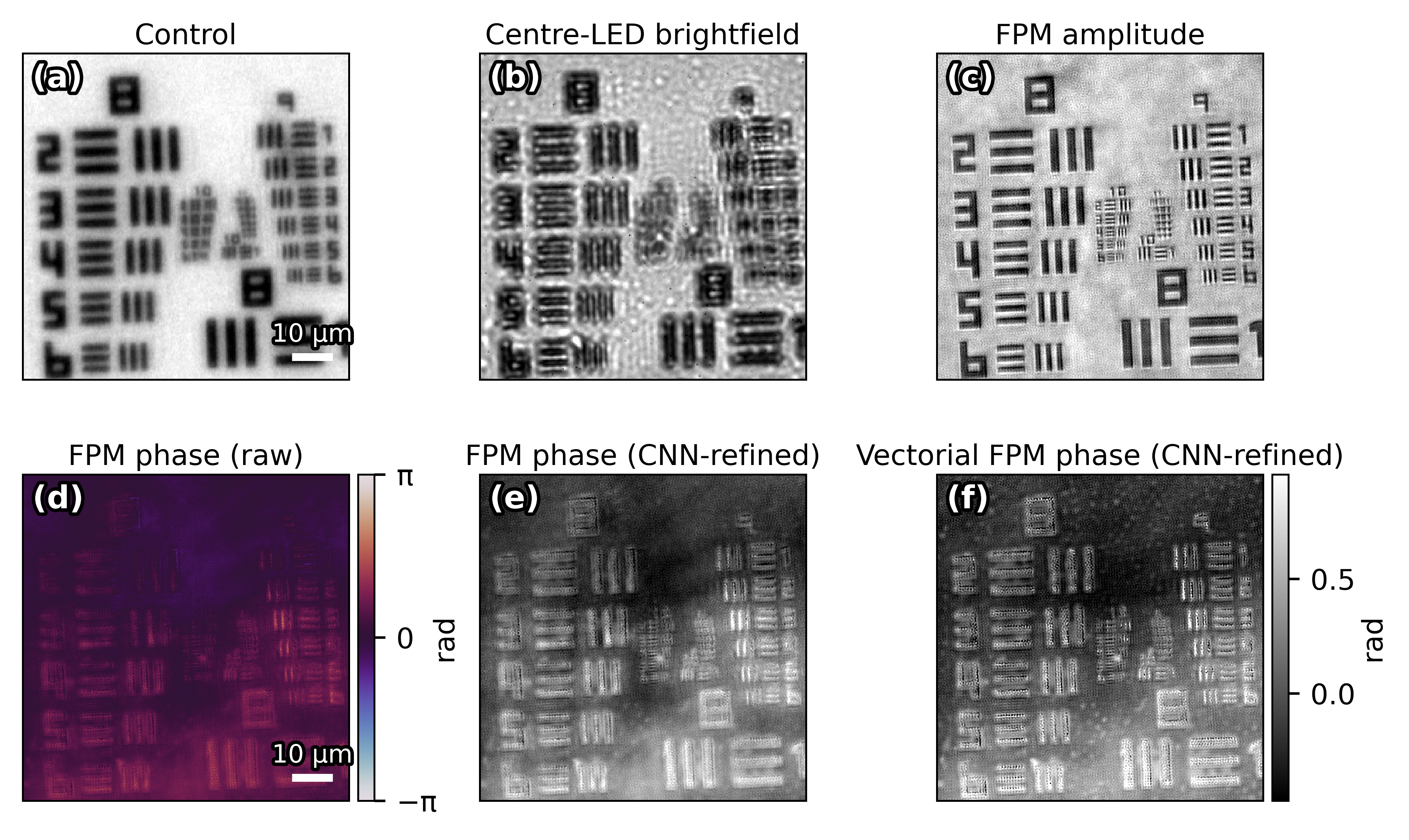}
    \caption{ROIs of the USAF target (not full FOV). (a) Control image (taken with full array LED illumination) with resolution to Group 9 element 5 (615\,nm). (b) Centre-LED brightfield image. (c) FPM amplitude with resolution to Group 10 element 6 (274\,nm). (d) Isotropic FPM reconstructed phase. (e) FPM phase after physics-informed refinement. (f) Vectorial PS-FPM phase reconstruction along the illumination polarisation, after refinement. Panels (e) and (f) share a colour scale.}
    \label{fig:USAF}
\end{figure}

The resolution gain comes from synthetic-aperture reconstruction, while physics-informed refinement corrects the low-frequency phase. With a measured effective objective NA of 0.32 at an LED height of 45\,mm and illumination up to NA 0.625, the theoretical synthetic NA is 0.945, giving a theoretical half-pitch resolution of 275\,nm and diagonal half-pitch of 243\,nm. On the USAF target (Fig.~\ref{fig:USAF}), the scalar reconstruction resolved Group 10 element 6 (274\,nm), compared with Group 9 element 5 (615\,nm) in the control image, an improvement of 2.24$\times$. The reconstruction therefore is close to the theoretical limit of the synthetic aperture. 

To identify what each part of the pipeline contributes, we removed the components one at a time in simulation. Modelling the sub-pixel position of each analyser channel raised the correlation of the reconstructed field with the ground truth from 0.71 to 0.969 and reduced the median slow-axis error from 7.4$^\circ$ to 3.9$^\circ$. In the USAF target data, the CNN significantly improved the phase reconstruction. However, in RBC experimental data, the physics-informed refinement reduced the residual by approximately 3.4\%. In denser samples, where EPRY already recovers the phase, no correction lowered the residual and the reconstruction remained unchanged.

\subsection{Polarimetric accuracy and calibration}
\label{sec:res_cal}

\begin{figure}[htbp]
    \centering
    \includegraphics[width=\textwidth]{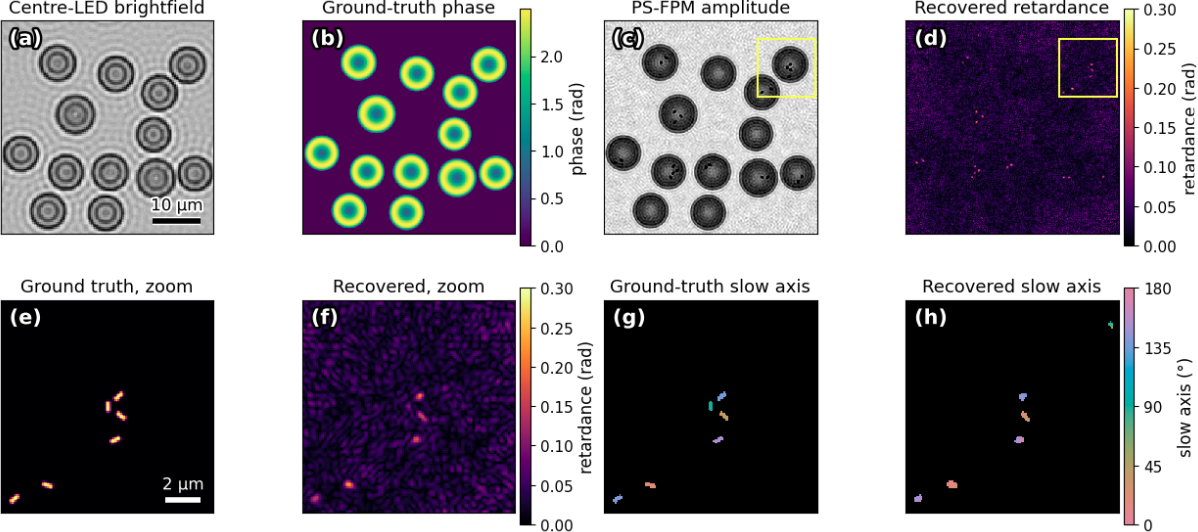}
    \caption{End-to-end pipeline of PS-FPM with idealised birefringent crystals. (a) The ground-truth amplitude. (b) The ground-truth phase. (c) Reconstructed PS-FPM amplitude. (d) Measured retardance. (e) ROI ground-truth retardance. (f) ROI reconstructed retardance, including system noise. (g) Ground-truth slow-axis orientation of the crystals. (h) Recovered slow-axis orientation, including noise and potential false detections.}
    \label{fig:sim_psfpm}
\end{figure}

We next tested whether the vectorial reconstruction recovers a known retarder, and whether the measured retardance and angles can be trusted on this instrument. In simulation, we reconstructed idealised birefringent crystals in RBCs (Fig.~\ref{fig:sim_psfpm}) with the full vectorial chain. The chain detected 99.4 $\pm$ 1.8\% (180/181), axis error 4.5 $\pm$ 1.6$^\circ$, correlation 0.969 $\pm$ 0.001 (n = 10), and the reconstructed $|E_x|$ correlated with the ground truth at 0.968. At the photon level of our acquisitions, the simulated glass noise floor was 0.031 $\pm$ 0.001\,rad (one state) and 0.021 \, rad (two states).

\newpage
Before analysing the birefringent specimens (gelatin fibres and hemozoin crystals), we characterised four properties of the polarised measurement: illumination state, noise floor, angular reference frame and the fast/slow-axis assignment. All of the tests used the same illumination, camera settings and processing as the specimen datasets; the results are summarised in Table~\ref{tab:calibration}, with more detail below.

\begin{table}[htbp]
    \centering
    \caption{Polarimetric calibration of the PS-FPM system.}
    \label{tab:calibration}
    \begin{tabular}{lll}
        \hline
        Property & Sample & Result \\
        \hline
        Illumination state & cell-free glass & DoLP 0.43; azimuth varies $<1^\circ$ \\
        Noise floor & USAF (clear glass) & 0.007\,rad median, 0.029 rad 95th pct.\\
        Edge artefact & USAF (chrome edges) & 0.111 $\rightarrow$ 0.016\,rad with channel alignment \\
        Angular frame & polarising film & $\psi = \varphi + 2.29^\circ$, rms 0.12$^\circ$, not mirrored \\
        Fast/slow axis & potato starch & tangential in 47/47 granules $\Rightarrow \theta_{\mathrm{slow}} = \theta + 90^\circ$ \\
        \hline
    \end{tabular}
\end{table}

The CP1L633 circular polariser is designed for 633\,nm, so at 520\,nm it produces elliptical rather than circular light. On cell-free glass, the degree of linear polarisation (DoLP) was 0.43-0.55 across datasets (0 for ideal circular light). We therefore measure the input state from the glass in every dataset. Its azimuth varied by less than 1$^\circ$ across the field of view and across all 23 brightfield LEDs, so a slowly varying glass reference per field is sufficient. On the USAF target, the apparent retardance on clear glass was 0.007\,rad (median) and 0.029\,rad (95th percentile), from the median of the nine central LEDs. At the chrome edges, resampling each analyser channel to the super-pixel centre reduced the apparent retardance from 0.111 to 0.016\,rad. The residual edge signal had no consistent axis relative to the edge (axis consistency 0.19, where 0 is random and 1 is fixed). This dataset was acquired with linear illumination to maximise channel misregistration artefacts. A linear polarising film, with its transmission axis marked by a hair, was imaged at 14 camera orientations spanning 180$^\circ$. The measured polarisation azimuth followed the hair direction with unit slope, $\psi = \varphi + 2.29^\circ$, with a root-mean-square (rms) residual of 0.12$^\circ$. The mirrored frame was rejected (rms residual 44.6$^\circ$), showing that the frame is not inverted relative to the image. We removed the measured 2.3$^\circ$ offset from all reported angles. Although polarisers fix the angular reference, they cannot distinguish the fast and slow axes. Published versions of Eq.~(11) have differed in their sign conventions on this point by 90$^\circ$ \cite{GholamiMayani:22}. We tested it using potato starch granules, which are positive spherulites whose slow axis is radial. For each granule, we fitted the hilum and compared the measured axis in the granule interior with the local radial direction. The measured axis was tangential in all 47 granules measured across five fields: it lay at 86.2$^\circ \pm$ 4.9$^\circ$ to the radial direction, with an inter-granule consistency of 0.99 and a median interior retardance of 0.49\,rad. All granules showed the same rotation sense, independently. The estimator therefore returns the fast axis for our illumination handedness, consistent with the sign correction of Mayani et al., $\theta_{\mathrm{slow}} = \theta + 90^\circ$, which we apply to all reported slow axes.

\subsection{Gelatin fibres: a non-dichroic specimen}
\label{sec:res_fibres}

\begin{figure}[htbp]
    \centering
    \includegraphics[width=\textwidth]{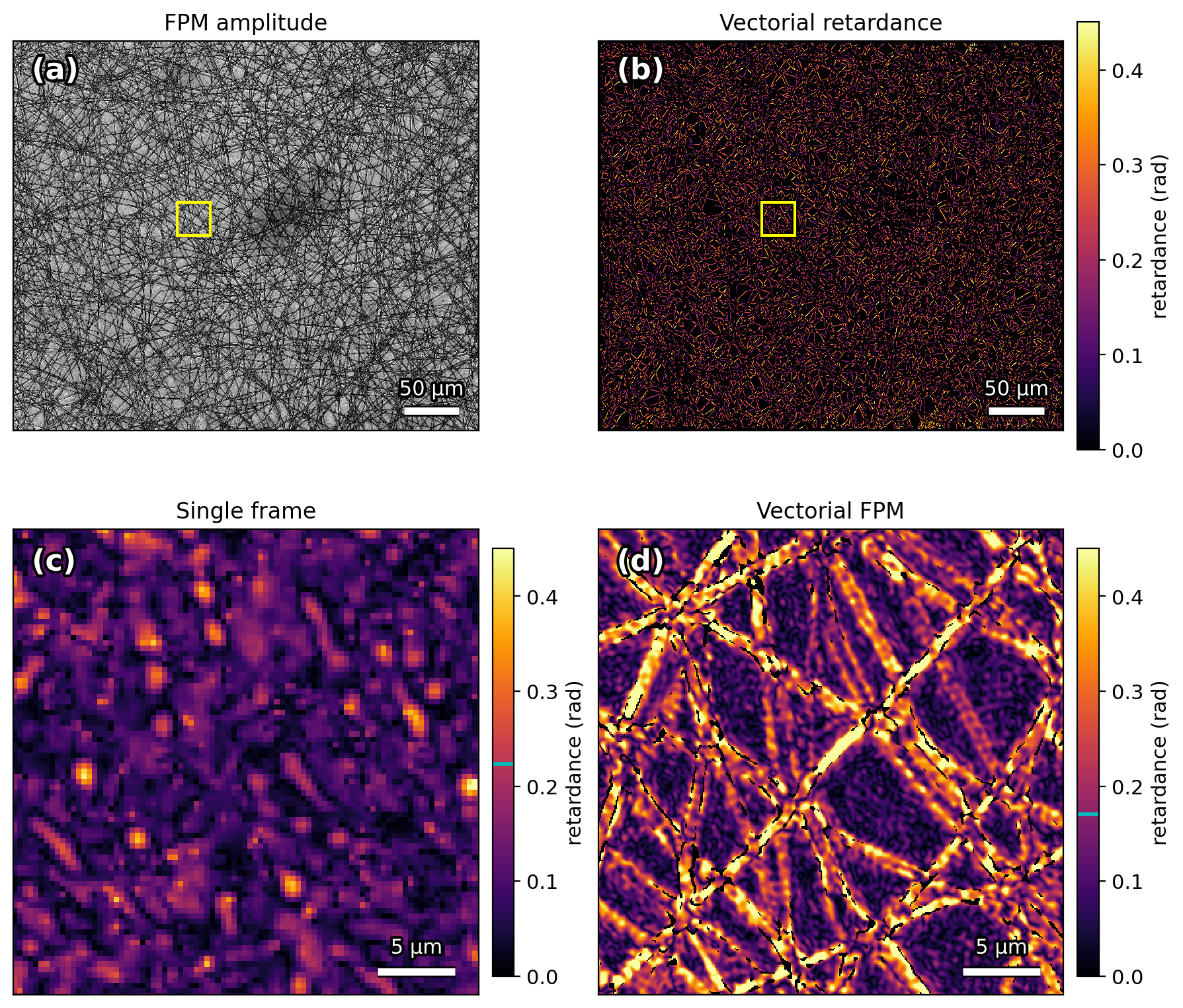}
    \caption{PS-FPM of electrospun gelatin fibres. (a) FPM amplitude of the full reconstructed field. The yellow box marks the $30\times30$\,\textmu m ROI used for (c) and (d). (b) Vectorial reconstruction of the FPM retardance on the segmented gelatin fibres. The fibres were detected as ridges in the amplitude image, before averaging the retardance over 4\,\textmu m along each fibre centre line. (c) Retardance calculated from a single raw frame under the centre LED, at the polarisation super-pixel (345\,nm). (d) Retardance from the vectorial FPM reconstruction of the same region. In panels (b), (c) and (d), retardance is formed from the reconstructed field components and referenced to fibre-free glass. The horizontal cyan line on (c) and (d) marks the noise floor due to the glass.}
    \label{fig:fibre_ret}
\end{figure}

The directional alignment of fibres within the extracellular matrix is a normal mechanical response to tissue strain and loading \cite{Lake2009, Wohlgemuth2024}. However, in disease contexts such as cancer, aligned fibres can act as migration pathways for dissemination from the tumour \cite{Ashworth2024, Provenzano2006}. Electrospinning of directionally biased substrates is a method of mimicking these parallel fibres in vitro. Typically, characterisation and quality control of electrospun substrates have required scanning electron microscopy, which is costly and often destroys the substrate. Unstained gelatin does not absorb at 520\,nm, so its anisotropy is birefringence alone, and the single-state estimator applies directly. The fibres therefore test whether the measured slow axis follows the sample rather than the instrument. Figure~\ref{fig:fibre_ret} compares the retardance from a single raw frame at the camera's native polarisation super-pixel with the vectorial FPM reconstruction of the same region. PS-FPM shows a significant improvement in resolution and contrast compared with the control image, especially in the phase image of the gelatin fibres.

\begin{figure}[htbp]
    \centering
    \includegraphics[width=\textwidth]{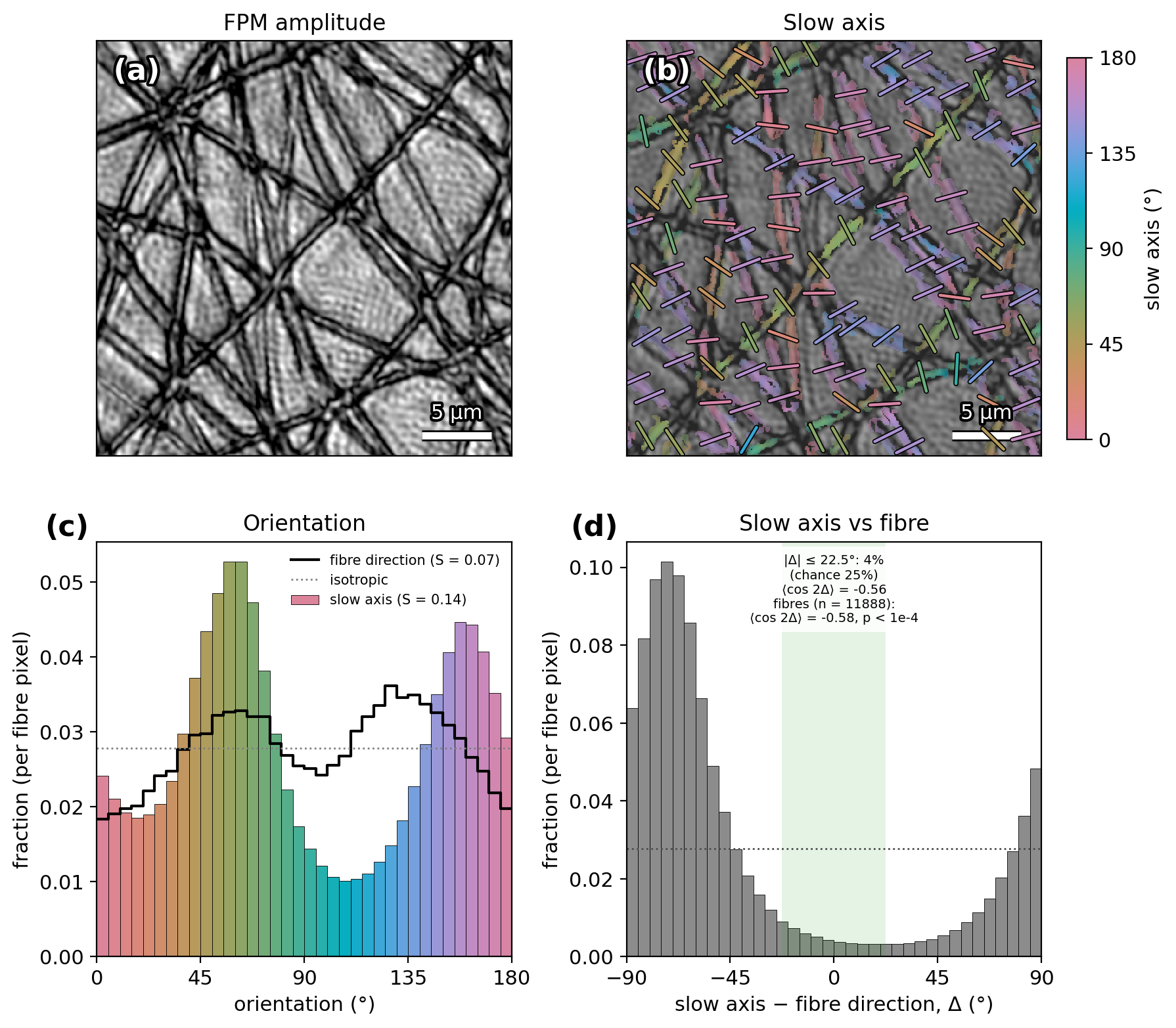}
    \caption{Slow-axis orientation of the fibres relative to their direction. (a) Zoomed FPM amplitude of the same ROI used in Fig.~\ref{fig:fibre_ret}. (b) Slow-axis orientation $\theta$ of the fibres, shown with a perceptually uniform cyclic colour map. Each bar shows the mean slow axis across a 2.5\,\textmu m cell. Angles are measured from the $+x$ axis, clockwise in the image. (c) Histograms over all fibre pixels of the slow axis ($\theta$) and of the fibre direction ($\varphi$, black line). Fibre direction is found from the fibre shape in the amplitude image. The dotted line is the level for a random (isotropic) distribution. The order parameters are $S = 0.15$ for the slow axis and $S = 0.08$ for the fibre direction, where $S = |\langle e^{2i\theta}\rangle|$ (0 = random, 1 = all aligned). (d) Difference between slow axis and local fibre direction, $\Delta = \theta - \varphi$ (0$^\circ$ = along the fibre, $\pm$90$^\circ$ = across it). The shaded band ($|\Delta| \leq 22.5^\circ$) would hold 25\% of pixels if $\theta$ and $\varphi$ were unrelated (dotted line); it holds 2\%. Mean $\langle\cos 2\Delta\rangle =  -0.67$ over pixels and over $n = 8582$ fibre segments (V-test, $p < 10^{-4}$). The slow axis therefore follows the direction of each fibre, perpendicular to the fibre axis at 75-90$^\circ$ to the fibre direction.}
    \label{fig:fibre_orient}
\end{figure}

As the fibres cover all orientations, the measured slow axis needs to be compared with the fibre direction found independently from the amplitude image. This tests whether the axis follows the sample (Fig.~\ref{fig:fibre_orient}). Over all fibre pixels, the band $|\Delta| \leq 22.5^\circ$ around the fibre direction would hold 25\% of pixels if the two angles were unrelated. Instead, the slow axis lay along / at 75-90$^\circ$ to the fibre direction, with $\langle\cos 2\Delta\rangle = $ $\pm$0.67 over pixels and over $n = 8582$ fibre segments (V-test, $p < 10^{-4}$). The measured slow axis therefore follows the direction of each fibre rather than a fixed instrument direction. We also measured the slow-axis orientation of the cells distributed across the fibres.

\newpage

\subsection{Hemozoin: a dichroic, sub-resolution specimen}
\label{sec:res_hz}

\begin{figure}[htbp]
    \centering
    \includegraphics[width=0.75\textwidth]{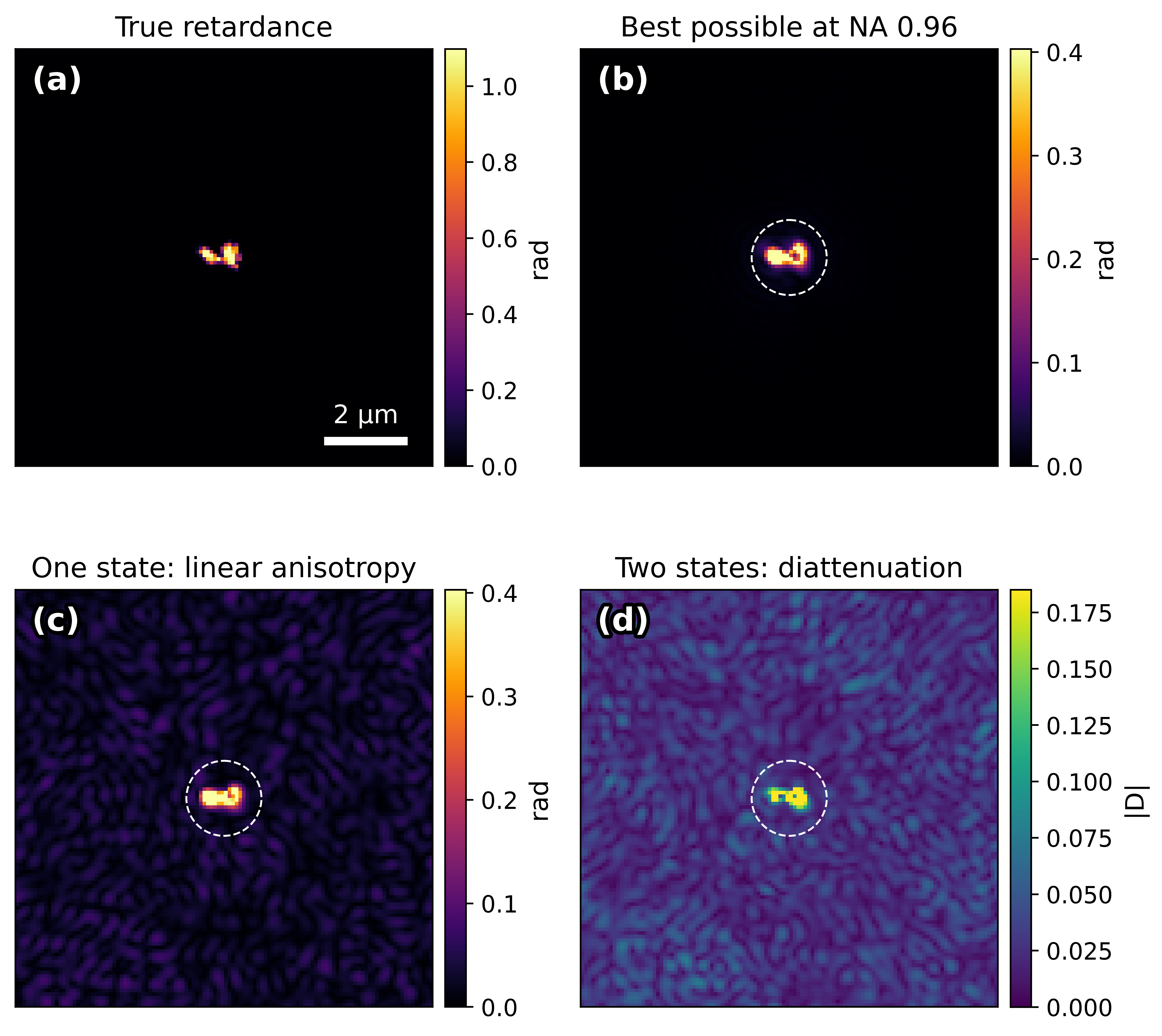}
    \caption{Simulated hemozoin (\textit{P.~falciparum}, late trophozoite, median 52 crystals per digestive vacuole, dry smear). (a) True retardance at the 86\,nm simulation sampling. (b) The best achievable result at the synthetic NA of 0.96 (noise-free, band-limited total linear anisotropy), where overlapping crystals yield more anisotropy than a single crystal. (c) One circular input state: linear anisotropy, in which birefringence and dichroism are combined. (d) Two input states: diattenuation, separated from retardance. Dashed circles mark the vacuoles. Panels (b) and (c) share a colour scale.}
    \label{fig:sim_hz_maps}
\end{figure}

Hemozoin differs from the fibres in two ways that matter for PS-FPM: its crystals are both birefringent and dichroic, and they are narrower than the resolution limit. We therefore first used the physically based hemozoin model (Section~\ref{sec:sim}) to predict what we can measure, and then imaged malaria-infected RBCs. At the synthetic NA of 0.96 (half-pitch 271\,nm), a typical \textit{P.~falciparum} crystal of $\sim$100$\times$450\,nm has a width of 37\% and a length of 166\% of the half-pitch, so individual crystals are partly resolved along their length but not across it. We averaged each recovered value over the crystals and their surroundings. We modelled two stages: early trophozoites ($\sim$2-10 crystals per digestive vacuole) and late trophozoites or schizonts ($\sim$20-96 crystals per vacuole). For early trophozoites, the best achievable anisotropy at the resolution of the reconstruction was $\sim$0.9 times the intrinsic value of one crystal; for late trophozoites and schizonts it was $\sim$2.1 times, because the crystals overlap within the vacuole (Fig.~\ref{fig:sim_hz_maps}b).

\begin{figure}[htbp]
    \centering
    \includegraphics[width=\textwidth]{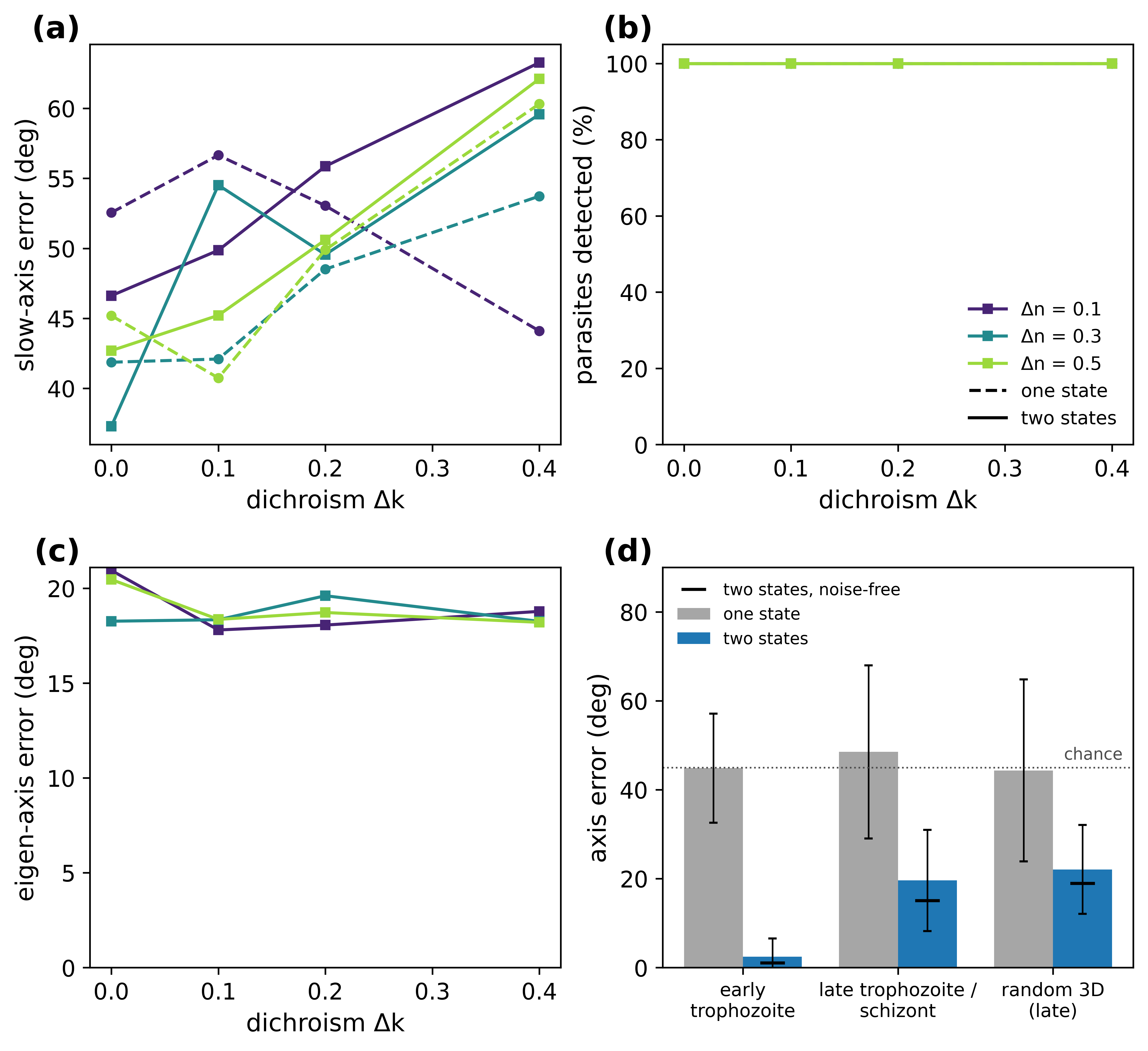}
    \caption{Simulated hemozoin (\textit{P.~falciparum}, dry smear) over uncertain optical constants ($\Delta n = 0.1$–$0.5$, $\Delta k = 0$–$0.4$; 25 random samples each, late trophozoites and schizonts). (a) Slow-axis error, (b) fraction of parasites detected and (c) two-state eigen-axis error (modulo 90$^\circ$), against the dichroism $\Delta k$; one input state dashed, two input states solid. We detected all parasites in every setting. (d) Axis error at the default constants for early trophozoites, late trophozoites and schizonts, and random three-dimensional crystal orientations: one input state (grey), two input states (blue), mean $\pm$ SD over samples; black ticks mark the noise-free two-state limit and the dotted line the chance level (45$^\circ$).}
    \label{fig:sim_hz_sweep}
\end{figure}

Below the resolution limit, the high mean refractive index of the crystal mixes its birefringence and dichroism. In a dry smear, crystals with retardance 0.32\,rad and diattenuation 0.21 appeared in the image as retardance 0.57\,rad and diattenuation 0.44 per late-stage vacuole, where the crystals overlap, and as 0.10\,rad and 0.30 for early trophozoites; under immersion oil, the late-stage values were 0.51\,rad and 0.65. With a single circular input state, both effects contribute to $Q_1$ and $Q_2$ (Eq.~\eqref{eq:Q}), so the reported $\delta$ is an effective linear anisotropy, and the recovered axis is biased. The single-state axis error was 41--60$^\circ$ across the range of $\Delta n$ and $\Delta k$ tested in a dry smear (Fig.~\ref{fig:sim_hz_sweep}a), no better than chance (45$^\circ$), and was the same without noise; under immersion oil it fell to 31 $\pm$ 11$^\circ$, and the two-state error to 12 $\pm$ 10$^\circ$. For early trophozoites, whose few crystals are nearly parallel, we recovered the crystal axis to 2.5 $\pm$ 4.1$^\circ$ (modulo 90$^\circ$). For late trophozoites and schizonts it was recovered to 18--21$^\circ$, close to the noise-free limit of 15--19$^\circ$ set by the disorder among the crystals in the vacuole. A linear polarising film as the second input state gave a comparable result to orthogonal circular states (25.7 $\pm$ 12.2$^\circ$ against 19.6 $\pm$ 11.4$^\circ$). For late-stage parasites, the two-state slow axis was assigned inconsistently (37--63$^\circ$), so the crystal axis is defined modulo 90$^\circ$. Staining has been reported not to induce retardance in non-birefringent tissue, although it can alter the measured magnitude \cite{Deng2023}. Because both the birefringence and dichroism of hemozoin are localised to the crystals, detection does not require separating them. In simulation, we detected every parasite with either one or two input states, at both stages, across all optical constants and with random three-dimensional crystal orientations (Fig.~\ref{fig:sim_hz_sweep}b,d).

\begin{figure}[htbp]
    \centering
    \includegraphics[width=\textwidth]{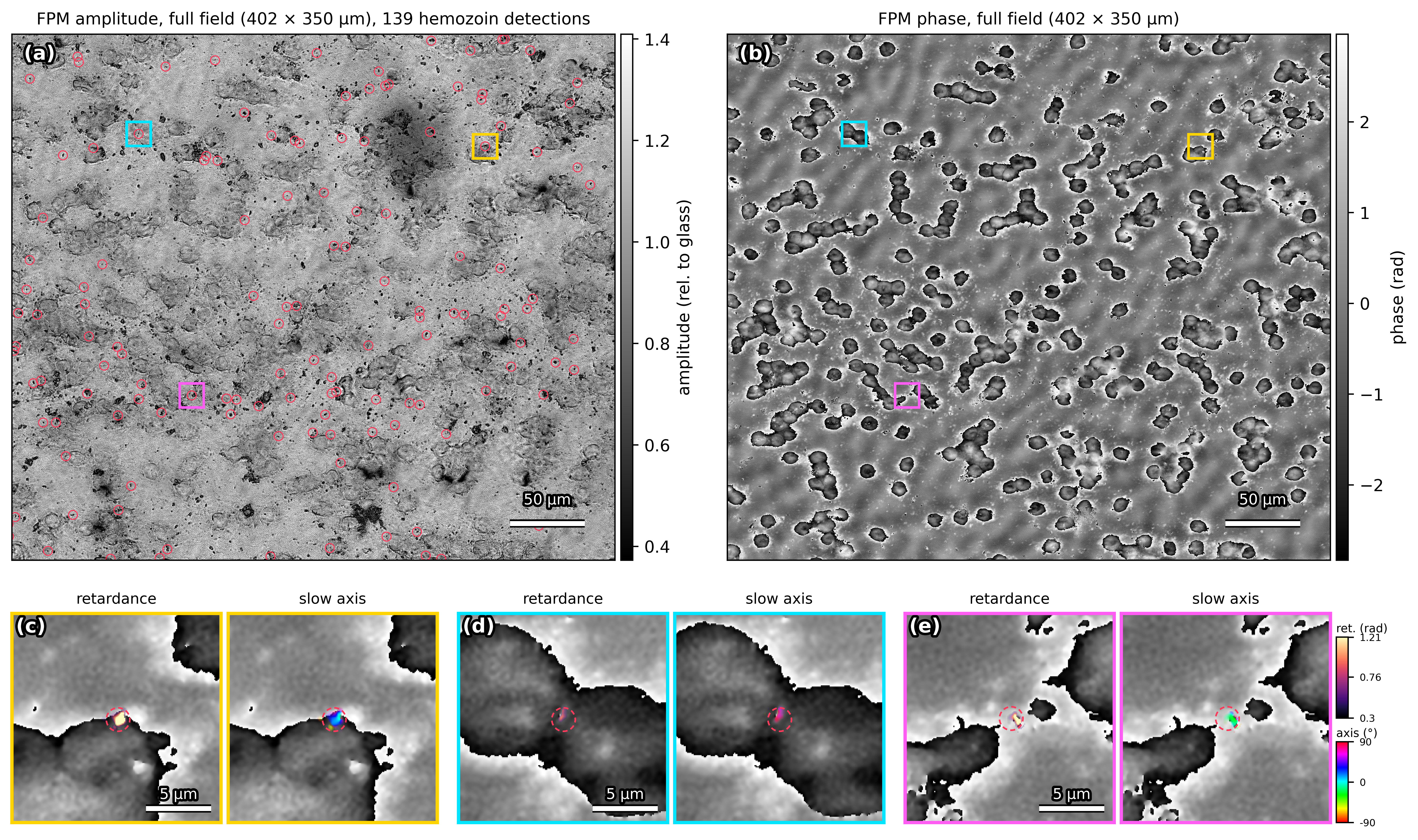}
    \caption{(a) FPM amplitude and (b) phase of the full field (402$\times$350\,\textmu m), from a second scan of the same field with a linear input state, registered to the circular scan; red circles mark hemozoin detections. (c--e) Three regions of interest (boxes in a, b): retardance, shown only within 1.2\,\textmu m of detected hemozoin, overlaid on the phase, and slow-axis orientation. Retardance, slow axis and detections are from a single circular input state; ROIs are the intracellular detections with the strongest and most uniform anisotropy.}
    \label{fig:malaria}
\end{figure}
We then imaged malaria-infected RBCs with the calibrated system (Fig.~\ref{fig:malaria}). At $\geq 8\sigma$, we found 32 round, coherent, dark, birefringent detections. With the boundary keep-out disabled, 0.04\% (dark tests) and 0.20\% (no dark tests) of cell-rim positions passed at $8\sigma$, so shape, coherence and absorption alone reject almost all edge signals. The detected hemozoin had a median effective retardance of 0.41\,rad (range 0.22--0.78\,rad, disc-averaged and therefore a lower bound).

\subsection{Comparison of simulation and experiment}
\label{sec:res_compare}

Table~\ref{tab:simexp} compares the quantities that were both simulated and measured. The simulations produce idealised RBCs, whereas malaria-infected cells in the experimental results are deformed by parasitic invasion and haemoglobin digestion, so cell morphology is not compared directly. The simulation predicts that hemozoin can be detected with one input state, but that its orientation and its separation into birefringence and dichroism require a second input state; the experiment confirmed single-state detection. However, a second input state, introduced with a linear polarising film, did not give a usable Jones matrix in our system; we therefore report hemozoin detection and its effective linear anisotropy from a single input state. Future work will require a matched circular polariser or quarter-wave plate, allowing measurement without moving optics.

\begin{table}[htbp]
    \centering
    \small
    \caption{Simulation compared with experiment. Resolution is the half-pitch along the $x$/$y$ axes (USAF bars); hemozoin values are for a dry smear unless stated, early trophozoite (about 2–10 crystals) and late trophozoite/schizont (about 20–96 crystals per vacuole); $\delta$, retardance; $D$, diattenuation.}
    \label{tab:simexp}
    \begin{tabularx}{\linewidth}{@{}>{\raggedright\arraybackslash}p{0.3\linewidth}
                                    >{\raggedright\arraybackslash}X
                                    >{\raggedright\arraybackslash}X@{}}
                \hline
        Quantity & Simulation & Experiment \\
        \hline
        Resolution (half-pitch) & 271\,nm (synthetic NA 0.96) & 274\,nm (USAF) \\
        Glass noise floor & 0.031\,rad & 0.007\,rad \\
        Edge artefact & 0.016\,rad aligned; 0.111 unaligned (as measured) & 0.016\,rad aligned; 0.111 unaligned \\
        Input state & DoLP 0.5 & DoLP 0.43 \\
        Hemozoin detected & 100\% at both stages (one or two states) & 32 dark, birefringent detections at $\geq 8\sigma$; none of 5000 control positions passed \\
        Hemozoin $\delta$ / $D$ & Late: 0.57\,rad / 0.44 per vacuole; early: 0.10\,rad / 0.30 (crystal: 0.32\,rad / 0.21) & Effective single-state retardance: median 0.41\,rad (range 0.22--0.78, disc-averaged, so a lower bound) \\
        Slow axis & One state: 49 $\pm$ 20$^\circ$ (chance level); two states: 2.5 $\pm$ 4.1$^\circ$ early, 20 $\pm$ 11$^\circ$ late (limit 15$^\circ$) & One state only: $S = 0.22$ \\
        \hline
    \end{tabularx}
\end{table}

\newpage
\section{Discussions and Future Work}
\label{sec:discussion}

\subsection{Open-source simulation and reconstruction}
\label{sec:disc_tools}
We present a new method for simulating PS-FPM. With characteristics similar to TorchOptics (an open-source Python package designed explicitly for Fourier optics), we developed a new platform to simulate wave interactions and propagation in both isotropic FPM and PS-FPM systems.  The open-source simulations let users test and modify the code for their own FPM setups and provide a TorchOptics-aligned template for other Fourier-optics simulations. Another critical aspect is the example code for creating RBC models that account for several optical properties. In addition, the hemozoin generation accurately emulates how the observer views malaria-infected RBCs under a microscope. The FPM app, developed by Rogalski et al. \cite{FPMAPP}, is an open-source GUI that enables robust reconstruction in MATLAB for FPM users. However, the app only supports simulation and reconstruction of images taken with isotropic FPM. Therefore, we build on this in Python to incorporate PS-FPM and more advanced reconstruction capabilities.  Improving accessibility to FPM, Walker et al. \cite{10.1093/mam/ozag103} have developed a 3D-printable FPM system that enables simpler/better alignment of the LED array and significantly reduces cost. The alignment, in particular, uses ImageJ/Fiji to perform a fast Fourier transform on an image of two side-by-side LEDs; when the Fourier rings overlap, the setup is aligned. This creates a fast, highly accurate, simple alignment protocol. 

PS-FPM will be particularly effective for image reconstruction tasks involving polarisation-sensitive biological structures, as shown in similar successful applications to cell imaging and kidney tissue damage detection \cite{Valentino2023-ld, GholamiMayani:22}.
The resulting open-source code we provide demonstrates three key advancements:

\begin{itemize}
    \item \textbf{Accurate optical modelling}– The simulation precisely reproduces wave propagation from LED array emission through the Fourier optics to detection by the polarisation-sensitive sensor.
    \item \textbf{Realistic sample representation} - Generated samples and the interactions between polarised illumination and malaria-infected RBCs, capturing the birefringent behaviour of biological samples. It also visualises the effect of light on RBCs, providing a relatively realistic view of the cell's absorption properties.
    \item \textbf{Improved reconstruction performance} - Data-driven calibration of the illumination geometry and lens aberrations removes the ghosting and blur that limit experimental FPM. The
vectorial reconstruction recovers the polarisation state at FPM resolution. The physics-informed refinement improves the quantitative low-frequency phase without training data.
\end{itemize}

\subsection{Applications}
\label{sec:disc_apps}
By integrating both polarisation and high-resolution Fourier ptychography, PS-FPM enhances contrast and reveals structural information that might otherwise remain hidden. A key example in our work is detecting hemozoin crystals in malaria-infected blood smears. Polarisation-sensitive information adds context and contrast to images across a wide range of fields, including materials science, biology, and, potentially, optics for surface analysis. Its use in malaria detection is significant, providing improved contrast. Overall, PS-FPM can improve the resolution, contrast, and optical information of both birefringent and normal specimens, offering unique capabilities for both research and industrial applications. 

Finally, we highlight that our single-state circular data enable slow-axis orientation measurements and provide the $Q_1/Q_2$ estimator for detecting the alignment of gelatin fibres electrospun onto a glass coverslip.

\subsection{Assumptions and limitations}
\label{sec:limits}
The birefringence model has several notable assumptions and limitations. The effects of specimen diattenuation and of crystals smaller than the resolution limit are quantified for hemozoin in Section~\ref{sec:res_hz}; the remaining assumptions are as follows.
\begin{enumerate}
  \item \textbf{Thin-specimen approximation.} As in isotropic FPM, the forward model assumes single scattering from a layer confined within the depth of field. Blood films are only a few microns thick and are therefore well suited to this approximation. We estimate sample tilt and defocus (see code data \cite{data}) thicker or strongly scattering specimens instead require a multislice model.
  \item \textbf{Hemozoin optical model.} Hemozoin is triclinic, but we model each crystal as uniaxial about its long axis. Its complex refractive indices at 520\,nm are not well established, so we report simulation results across a range of birefringence and dichroism rather than for a single value.
  \item \textbf{Single input state.} With one circular input state, the estimator of Eq.~(11) is exact only for non-dichroic specimens. For dichroic specimens such as hemozoin, it reports an effective linear anisotropy, and orientation measurements require a second input state.
  \item \textbf{Calibration.} Retardance is referenced to the cell-free glass region in each dataset, ensuring consistency across the field of view and between datasets. Absolute values should nevertheless be validated with a calibrated waveplate before quantitative comparison with other instruments.
\end{enumerate}

\subsection{Future work}
\label{sec:future}
Future work aims to improve the hardware, software, and clinical approaches for PS-FPM. A hardware improvement will be to add a quarter-wave plate matched to the illumination wavelength, to provide circular rather than elliptical light and enable two-state measurements. To improve acquisition rates and data efficiency, multiplexed illumination can be employed, together with algorithmic and lensless techniques such as those of Kabuli et al. \cite{Kabuli:26}; there is also potential for lensless PS-FPM more generally. To image thicker samples, the vectorial model could be extended into a multislice or tomographic vectorial forward model \cite{Li2018}. Optical clearing could be used alongside it, as clearing suppresses scattering and refraction artefacts \cite{Costantini:19}. Together, these would extend PS-FPM to malaria-infected tissue samples and to glioblastoma cells spread across gelatin fibres. Repeated measurements using this PS-FPM on malaria samples could also provide an additional confirmation mechanism for parasite presence (if there is any doubt about parasite presence/identification from the stained section). It could also help determine how hemozoin develops, as the parasite develops in the red blood cell. Additionally, by combining PS-FPM, OpenFPM, and Pol-ModMicro \cite{10.1093/mam/ozag103, eadie2023polarisedlightmodularmicroscopy}, low-cost, open-source microscope systems can help with malaria detection, enabling remote, deployable access for screening. Detection alone, without slow-axis or orientation measurements, needs only a single input state, so such systems could use cheaper polarisers and potentially 3D-printed lenses to further reduce the cost.

\section{Conclusion}
\label{sec:conclusion}
We provide open-source software, built on the TorchOptics library \cite{filipovich2024torchopticsopensourcepythonlibrary}, for simulating both isotropic and polarised Fourier ptychography microscopy, including a hemozoin model with both birefringence and dichroism. We also provide a reconstruction pipeline that combines data-calibrated EPRY, a vectorial PS-FPM reconstruction, and an untrained physics-informed network for phase refinement; on a USAF target, it resolved 274 nm (close to the along-axis limit of the synthetic aperture). A calibration protocol of glass, a USAF target, polarising film and potato starch fixed the input state, the noise floor, the angular reference frame and the fast/slow-axis assignment; for our illumination, the single-state estimator returns the fast axis. In gelatin fibres, which are birefringent but not dichroic, the measured slow axis followed the direction of each fibre. For hemozoin, which is both birefringent and dichroic and narrower than the resolution limit, the simulation shows that a single input state detects every parasite but cannot separate the two effects or recover their orientation, whereas two input states recover the crystal axis to within $\sim$3$^\circ$ in early trophozoites and $\sim$20$^\circ$ in late-stage parasites. Experimentally, a single circular input state detected 32 hemozoin detections at $\geq 8\sigma$, with a median effective retardance of 0.41 rad, within the range simulated for early and late stages.

\begin{backmatter}
\bmsection{Funding}
FE and DF acknowledge doctoral research funding from the EPSRC Doctoral Training Partnership Award [EP/W524670/1]. CS and DF acknowledge support from The Neurosciences Foundation [Project: Harnessing interdisciplinary mechanobiological characterisations of medulloblastoma as prompt for novel therapeutic approaches], and Tenovus Scotland [Project S25-08]. MPG was supported by a Wellcome Early Career Award Fellowship. LDW was supported by the Engineering and Physical Sciences Research Council [EP/Y528833/1] and the UK Government’s Department for Science, Innovation \& Technology through the National Measurement System. GM was supported by the Leverhulme Trust. AK wishes to acknowledge the support of the Leverhulme Trust Early Career Fellowship, EPSRC funding to the UK Quantum Technology Hub in Quantum Enhanced Imaging (QuantIC) [EP/M01326X/1] and the UK Quantum Technology Research Hub in Sensing, Imaging and Timing (QuSIT) [EP/Z533166/1].

\bmsection{Acknowledgment}
The authors thank Gillian Parker and Luis Tavernelli for the instruction and training in malaria cell culture. The authors also thank Luis Tavernelli and Matthias Marti for donating \textit{Plasmodium falciparum} used in the experimental images.

\bmsection{Disclosures}
The authors declare no conflicts of interest.

\bmsection{Data Availability Statement}
The research data (code, sample data and reconstruction pipeline) underpinning this publication can be accessed at \url{https://doi.org/10.15129/1a59b2b0-24e9-465e-9e79-d06ee779a5c9} \cite{data}. 

\end{backmatter}

\bibliography{sample}

\end{document}